\documentclass[aps,prl,reprint,groupedaddress,longbibliography]{revtex4-2}
\usepackage[T1]{fontenc}
\usepackage[utf8]{inputenc}
\usepackage{amsmath,amssymb,graphicx,booktabs}
\usepackage[hidelinks]{hyperref}
\newcommand{\SMainFig}[2]{\hyperref[#1]{#2}}
\begin{document}
\title{Electrostatic magic for flat-band regeneration in rhombohedral graphene}

\author{Hao Zhong}
\author{Shixiang Lin}
\author{Anqi He}
\author{Peihang Li}
\author{Xingzhe Wang}
\author{Shuming Yu}
\author{Dingkun Qin}
\author{Nan Xu}
\email{nxu@whu.edu.cn}
\affiliation{Institute for Advanced Studies, Wuhan University, Wuhan 430072, China}

\date{December 23, 2026}

\begin{abstract}

Flat electronic bands can originate from lattice geometry, moiré reconstruction or electronic interactions. Here we demonstrate a distinct route through electrostatic reconstruction in rhombohedral graphene. Combining angle-resolved photoemission spectroscopy with self-consistent full-band calculations, we find that one-sided electrostatic detuning increases the dispersion of the native surface flat band while generating a new low-dispersion band from interlayer-hybridized states. Electrostatic detuning reorganizes the orbital character and rebalances competing surface- and bulk-directed kinetic processes, suppressing the leading momentum dependence. The reconstructed band remains narrow over a finite momentum range, with enhanced band-centered spectral concentration and substantial momentum-dependent redistribution of its layer character. Increasing the graphene thickness generally extends the low-dispersion momentum range and reduces the characteristic energy excursion, reflecting the role of the extended interlayer kinetic network. Our findings establish electrostatic reconstruction as a route to flat-band engineering without modifying the underlying crystal lattice.

\end{abstract}
\maketitle


\section*{Introduction}

Flat electronic bands provide a platform for emergent quantum phenomena by suppressing kinetic energy relative to electronic interactions. In single-particle systems, band flatness can originate from the geometry and connectivity of the underlying lattice, as exemplified by destructive interference between hopping paths in kagome and Lieb lattices \cite{ref01,ref02}. Moiré engineering extends this geometrical principle by introducing a long-wavelength modulation of interlayer coupling, making band dispersion tunable through structural parameters \cite{ref03,ref04}. A particularly striking realization is magic-angle twisted bilayer graphene, where the suppression of the Dirac velocity gives rise to narrow bands hosting correlated insulating and superconducting states \cite{ref03,ref05,ref06}. While these approaches design the spatial organization of the lattice to suppress electronic motion, electrostatic control offers a complementary means of manipulating electrons without altering the underlying lattice geometry.

In two-dimensional quantum materials, electrostatic control has become a powerful tool for tuning carrier density, band alignment and layer polarization \cite{ref07}. Its versatility is particularly evident in rhombohedral graphene (RG), where electrical control of the native narrow bands has revealed half- and quarter-metallic states, superconductivity and intervalley-coherent phases \cite{ref08,ref09,ref10,ref11}. Combined with moiré engineering, electrostatic control has further enabled access to fractional quantum anomalous Hall states in rhombohedral pentalayer graphene aligned with hexagonal boron nitride \cite{ref12,ref13}. Beyond controlling band filling and electronic interactions, an electrostatic potential can also reshape the band structure itself. In rhombohedral graphite, for example, in situ electron doping has been shown to split the native surface flat band, increasing the bandwidth of the lower branch by nearly an order of magnitude while leaving the upper branch pinned near the Fermi level \cite{ref14}. This contrasting response suggests that electrostatics can control the kinetic energy within different orbital sectors, opening a route not only to tuning the filling of existing flat bands but also to creating new ones.

Here we demonstrate electrostatically induced flat-band regeneration in RG. Angle-resolved photoemission spectroscopy (ARPES) on 17-layer RG reveals that surface potassium doping progressively increases the dispersion of the native flat band while giving rise to a distinct low-dispersion band near the Fermi level. Self-consistent calculations reproduce this evolution and identify the emergent band as a reconstructed interlayer-hybridized state. The layer-dependent electrostatic potential rebalances competing kinetic processes, leading to a strong suppression of dispersion that becomes more pronounced in thicker stacks. This mechanism enables flat-band engineering within a fixed crystalline lattice.

\section*{Results}

\subsection*{Electrostatic reconstruction and kinetic cancellation}

\begin{figure}[!htbp]\centering

\includegraphics[width=.9\linewidth,height=.702\textheight,keepaspectratio]{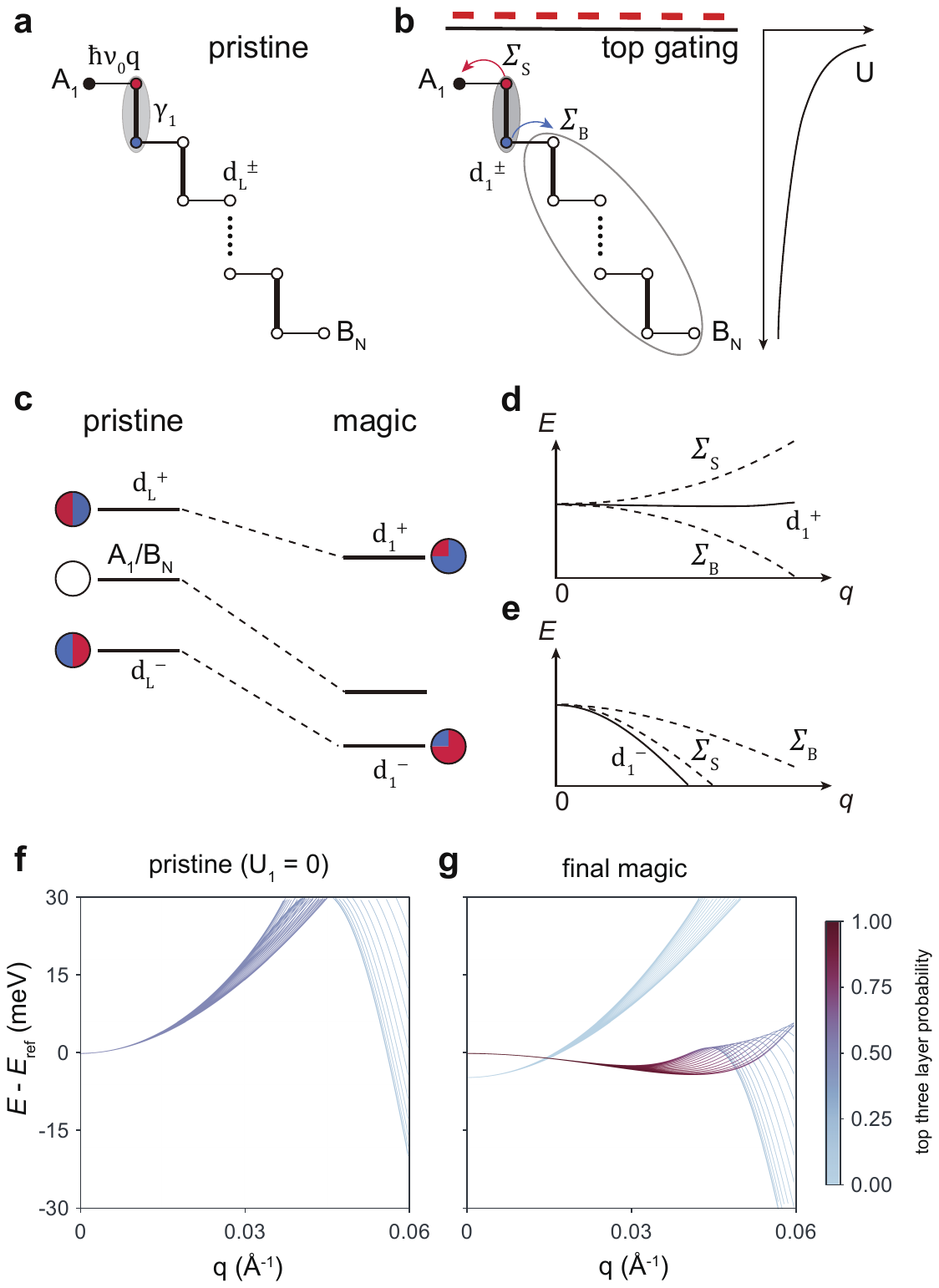}

\caption{Electrostatic reconstruction and kinetic cancellation in rhombohedral graphene. a, Schematic layer--orbital network of pristine RG. b, Electrostatic detuning profile and surface- and bulk-directed kinetic channels (\ensuremath{\Sigma}\ensuremath{_{S}}, \ensuremath{\Sigma}\ensuremath{_{B}}). c, Schematic evolution of dimer and surface energies and dimer orbital weights. d, Schematic competition of opposite-sign kinetic corrections for d\ensuremath{_{1}}\ensuremath{^{+}}. e, Reinforcement of same-sign corrections for d\ensuremath{_{1}}\ensuremath{^{-}}. f, Full SWMcC spectra of pristine N = 17 RG. g, Spectra of the selected self-consistent magic state. In f and g, 13 momentum directions are shown. Energies are relative to the respective valley-center references; colors indicate the combined probability on the top three layers.}\label{main:fig:1}

\end{figure}

Rhombohedral stacking provides a layer--orbital network in which the dominant interlayer hopping \ensuremath{\gamma}\ensuremath{_{1}} couples B\ensuremath{_{l}} and A\ensuremath{_{l+1}}, leaving the outer non-dimer orbitals A\ensuremath{_{1}} and B\ensuremath{_{N}} to form the native low-energy surface sector (Fig.~\ref{main:fig:1}a). One-sided electrostatic doping generates a layer-dependent potential U\ensuremath{_{l}} that is strongest at the exposed surface and decays into the stack (Fig.~\ref{main:fig:1}b). The native A\ensuremath{_{1}}-derived band shifts to lower energy, whereas the internal dimer states respond differently to the potential (Fig.~\ref{main:fig:1}c). In the pristine nearest-neighbor model at the valley center, the internal dimers form degenerate manifolds at \ensuremath{\pm}\ensuremath{\gamma}\ensuremath{_{1}}. Under detuning, the upper and lower states of the first dimer, B\ensuremath{_{1}}--A\ensuremath{_{2}}, separate from the other dimer states and acquire predominantly A\ensuremath{_{2}} and B\ensuremath{_{1}} character, respectively (Fig.~\ref{main:fig:1}c). This orbital reconstruction brings the upper dimer-derived state, denoted d\ensuremath{_{1}}\ensuremath{^{+}} and hereafter referred to as Generation 1 (Gen1), into the low-energy region. Gen1 therefore has a different orbital origin from the native surface band.

The orbital reconstruction changes how the dimer states propagate through the surrounding lattice. At finite momentum, the B\ensuremath{_{1}} component couples to the outer surface orbital A\ensuremath{_{1}}, whereas the A\ensuremath{_{2}} component couples through B\ensuremath{_{2}} to the deeper rhombohedral stack. These virtual processes give rise to surface- and bulk-directed kinetic corrections, \ensuremath{\Sigma}\ensuremath{_{S}} and \ensuremath{\Sigma}\ensuremath{_{B}} (Fig.~\ref{main:fig:1}b). Electrostatic detuning changes both the dimer orbital composition and the energy denominators of the virtual processes. For the upper dimer state d\ensuremath{_{1}}\ensuremath{^{+}}, the two corrections have opposite signs at leading order and can nearly cancel (Fig.~\ref{main:fig:1}d). For the lower state d\ensuremath{_{1}}\ensuremath{^{-}}, they have the same sign and instead reinforce one another (Fig.~\ref{main:fig:1}e). This branch selectivity identifies competition between dressed kinetic processes, rather than a reduction of the bare hopping amplitudes, as the mechanism for band flattening.

An illustrative minimal \ensuremath{\gamma}\ensuremath{_{0}}--\ensuremath{\gamma}\ensuremath{_{1}} model with an exponential layer potential U\ensuremath{_{l}} = \ensuremath{-}V\ensuremath{\alpha}\ensuremath{^{l-1}} quantifies this mechanism. For N = 17, V = 0.605 eV and \ensuremath{\alpha} = 0.5, the surface- and bulk-directed quadratic contributions to d\ensuremath{_{1}}\ensuremath{^{+}} are +22.9 and \ensuremath{-}26.6 eV \ensuremath{\text{\AA}}\ensuremath{^{2}}, leaving a much smaller residual coefficient of approximately \ensuremath{-}3.7 eV \ensuremath{\text{\AA}}\ensuremath{^{2}}. In contrast, the corresponding contributions to d\ensuremath{_{1}}\ensuremath{^{-}} are both negative. The strong suppression of the leading term does not eliminate higher-order and cross-channel propagation, which also determine the finite-momentum dispersion.

We next calculate the electronic structure of 17-layer RG using the full Slonczewski--Weiss--McClure (SWMcC) Hamiltonian \cite{ref15,ref16}, with the layer potential determined self-consistently within the Hartree approximation \cite{ref17,ref18,ref19,ref20}. Figures~\ref{main:fig:1}f and \ref{main:fig:1}g compare the calculated pristine and selected magic spectra, respectively, with energies referenced to their corresponding valley-center energies. All eigenvalues in the displayed window are colored by their combined probability on the top three layers. At the selected electrostatic condition (U\ensuremath{_{1}} \ensuremath{\approx} \ensuremath{-}0.679 eV, n\ensuremath{_{\mathrm{ext}}} \ensuremath{\approx} 4.73 \ensuremath{\times} 10\ensuremath{^{13}} cm\ensuremath{^{-2}}), a new band with strong near-surface character remains weakly dispersive over a substantial momentum range. While doping increases the dispersion of the native surface band, the reconstructed Gen1 state acquires its flatness through the reorganized kinetic network. A new low-dispersion state can thus emerge within an unchanged rhombohedral lattice.

\begin{figure*}[t]\centering

\includegraphics[width=.8\linewidth,height=.624\textheight,keepaspectratio]{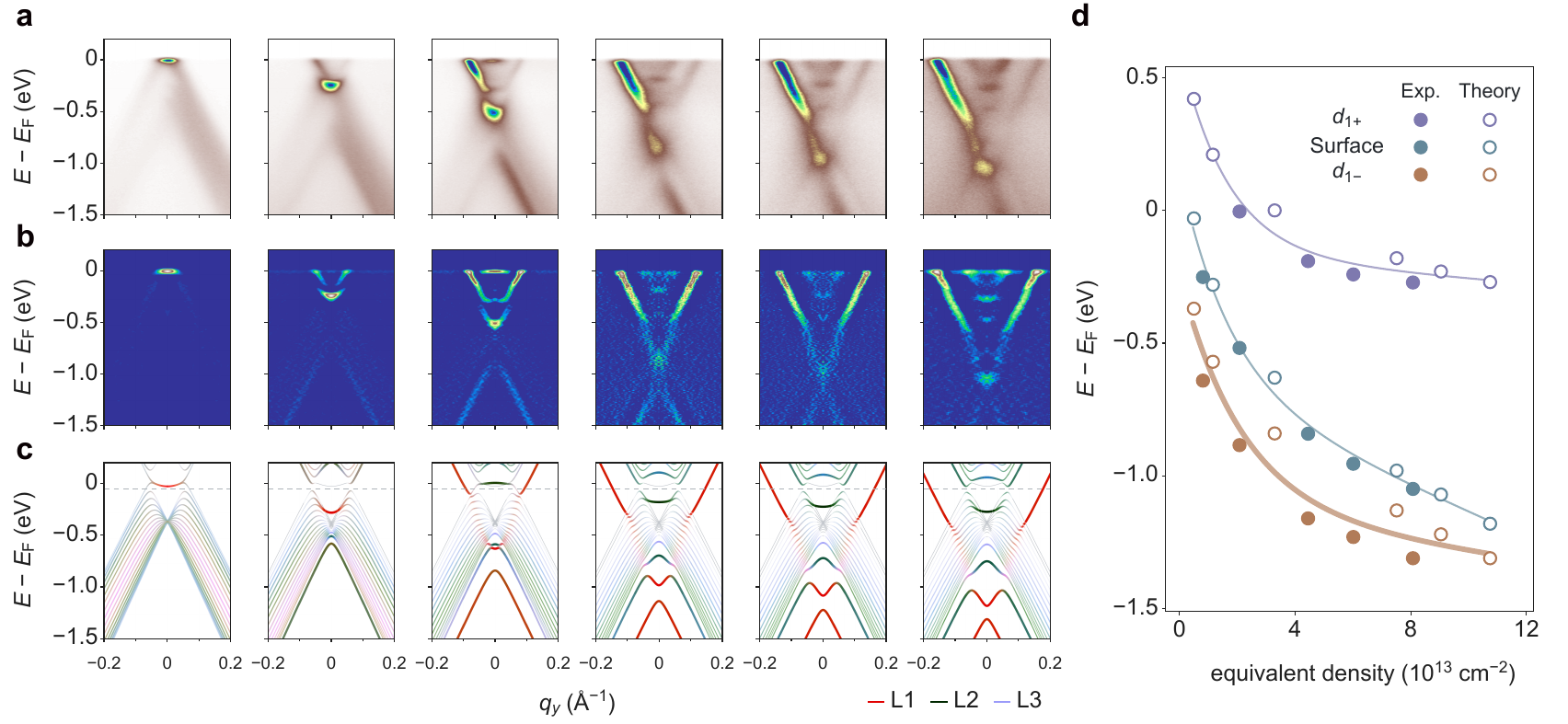}

\caption{Spectroscopic observation of electrostatically induced flat-band reconstruction. a, ARPES spectra of 17-layer RG at six successive potassium-doping levels. b, Corresponding symmetrized curvature plots. c, Calculated full-band spectra along the self-consistent doping sequence; red, green and blue indicate layers 1, 2 and 3, respectively, with line widths indicating the corresponding layer probabilities. d, Experimental (filled circles) and calculated (open circles) valley-center energies of the native surface band and upper and lower dimer-derived branches as a function of equivalent carrier density, in units of 10\ensuremath{^{13}} cm\ensuremath{^{-2}}.}\label{main:fig:2}

\end{figure*}

\subsection*{Spectroscopic observation of flat-band regeneration}

To examine the predicted reconstruction, we track the electronic structure of 17-layer RG near the K point by ARPES during in situ potassium deposition. Figure~\ref{main:fig:2}a presents the spectra at six successive doping levels, and Fig.~\ref{main:fig:2}b shows the corresponding symmetrized curvature plots. Initially, the native surface flat band lies near the Fermi level. Electron doping progressively shifts this band to higher binding energy and increases its dispersion. At an intermediate equivalent carrier density of n\ensuremath{_{\mathrm{eq}}} \ensuremath{\approx} 2.1 \ensuremath{\times} 10\ensuremath{^{13}} cm\ensuremath{^{-2}}, a new low-dispersion feature appears near the Fermi level while the native surface band has already become substantially dispersive. At higher doping, the reconstructed feature shifts to higher binding energy and its dispersion evolves further. The different responses of the two bands to the same electrostatic perturbation indicate a reconstruction rather than a rigid shift of the native spectrum.

The self-consistent full-band spectra in Fig.~\ref{main:fig:2}c reproduce the non-rigid evolution of the measured dispersions, including the increased dispersion of the native surface band and the emergence of a new low-energy branch. The layer-resolved calculations identify the emergent feature with d\ensuremath{_{1}}\ensuremath{^{+}}, while the native A\ensuremath{_{1}}-derived band evolves separately. The lower dimer-derived branch d\ensuremath{_{1}}\ensuremath{^{-}} also moves to larger binding energy with doping. The joint evolution of the three branches provides a spectroscopic test of the electrostatic reconstruction proposed in Fig.~\ref{main:fig:1}.

Figure~\ref{main:fig:2}d compares the experimental and calculated valley-center energies of the surface band and the two reconstructed dimer branches. The experimental equivalent density n\ensuremath{_{\mathrm{eq}}} is obtained by matching the Fermi wavevector of the dominant surface band to that of the self-consistent calculations and assigning the corresponding total transferred density n\ensuremath{_{\mathrm{ext}}} (Methods). All three branches shift to higher binding energy with increasing doping, but their rates of change differ substantially. In particular, the upper dimer branch shifts more weakly than the native surface and lower dimer branches at higher doping. The calculations reproduce the ordering and overall evolution of these energies, although quantitative differences remain. The relative ARPES intensities are qualitatively consistent with the calculated layer character: features associated with the first layer are generally strongest, followed by those associated with the second and deeper layers. Because the layer probabilities do not include photoemission matrix elements, this is not a quantitative intensity comparison. The combined agreement in layer character, band energies and momentum-dependent dispersions supports the identification of the emergent flat band as an electrostatically reconstructed state.

\subsection*{Finite-momentum flatness and spectral concentration}

\begin{figure}[tbp]\centering

\includegraphics[width=\linewidth,height=.78\textheight,keepaspectratio]{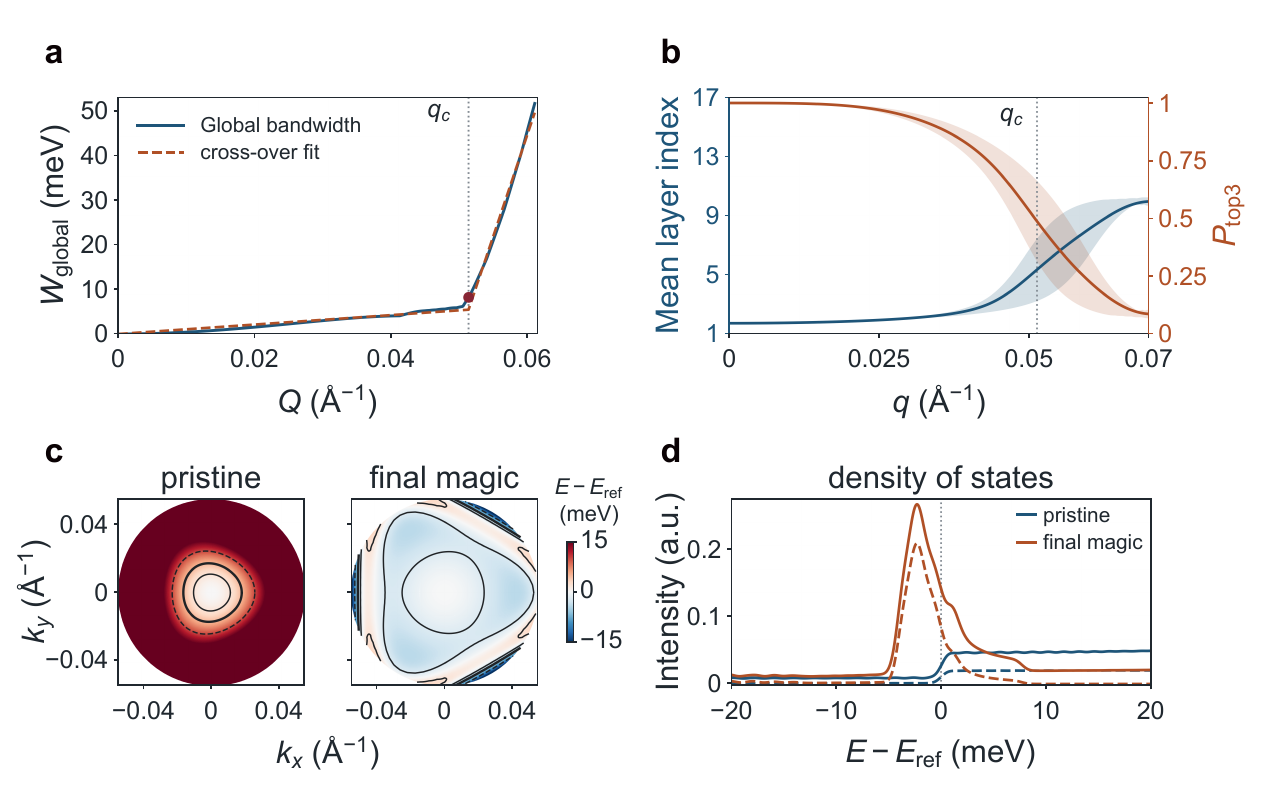}

\caption{Finite-momentum flatness, layer character and density of states. a, Cumulative bandwidth W\ensuremath{_{\mathrm{global}}}(Q) (solid line) and constrained two-regime fit (dashed line). The vertical line marks q\ensuremath{_{c}} and the dot marks W\ensuremath{_{c}} on the sampled envelope. b, Mean layer index and top-three-layer probability P\ensuremath{_{\mathrm{top3}}} of the reconstructed state versus momentum; shading denotes the interquartile ranges across valid directions. c, Momentum-space energy maps for pristine (left) and selected magic (right) configurations, with thin solid, thick solid and dashed contours corresponding to \(\lvert E-E_{\mathrm{ref}}\rvert=2,\ 5\) and \(10\) meV, respectively. d, Total (solid) and top-three-layer projected (dashed) DOS for pristine and magic states under common integration and broadening, shown on the same relative intensity scale. Energies in c and d are referenced to the respective valley-center energies, not to the chemical potentials.}\label{main:fig:3}

\end{figure}

Having established the microscopic origin of band flattening, we now quantify its magnitude and momentum extent. We evaluate the cumulative bandwidth of the reconstructed Gen1 branch within a variable radial momentum cutoff Q:

\begin{equation}\label{main:eq:bandwidth}
W_{\mathrm{global}}(Q)=\max_{q\leq Q,\theta}\epsilon(q,\theta)-\min_{q\leq Q,\theta}\epsilon(q,\theta),
\end{equation}

where \ensuremath{\epsilon}(q, \ensuremath{\theta}) = E\ensuremath{_{\mathrm{Gen1}}}(q, \ensuremath{\theta}) \ensuremath{-} E\ensuremath{_{\mathrm{Gen1}}}(0), and the extrema are taken over uniquely identified eigenvalues along the 13 sampled radial directions spanning 0\ensuremath{^\circ}--60\ensuremath{^\circ}. The magic state is selected on the basis of a small bandwidth over a finite momentum interval within the primary magic region of the self-consistent tuning trajectory. To characterize the selected state, we fit W\ensuremath{_{\mathrm{global}}}(Q) with two continuous linear regimes (Fig.~\ref{main:fig:3}a). The fit identifies the crossover momentum q\ensuremath{_{c}}, and the associated bandwidth W\ensuremath{_{c}} = W\ensuremath{_{\mathrm{global}}}(q\ensuremath{_{c}}) is read from the sampled envelope. For the selected 17-layer state at n\ensuremath{_{\mathrm{ext}}} = 4.73 \ensuremath{\times} 10\ensuremath{^{13}} cm\ensuremath{^{-2}}, q\ensuremath{_{c}} \ensuremath{\approx} 0.051 \ensuremath{\text{\AA}}\ensuremath{^{-1}} and W\ensuremath{_{c}} \ensuremath{\approx} 8.2 meV. These are calculated finite-momentum characteristics, not experimental linewidths or a bandwidth measured directly by ARPES.

Despite its weak dispersion, the reconstructed state's wave function changes substantially with momentum (Fig.~\ref{main:fig:3}b). At q = 0, the mean layer index is approximately 1.73 and almost all the probability lies within the top three layers. With increasing q, the probability is redistributed into deeper layers, leading to an increasing mean layer index and a decreasing top-three-layer weight. The change becomes particularly pronounced around q\ensuremath{_{c}}. Within the magic interval, the small energy variation persists despite considerable spatial redistribution, revealing that the flatness is a property of the multilayer kinetic network rather than an isolated local dimer.

The momentum-space energy maps in Fig.~\ref{main:fig:3}c complement the radial analysis. Energies are referenced to the corresponding valley-center energies, with contours indicating constant-energy boundaries. The reconstructed-state map displays an extended anisotropic low-energy region with threefold character, providing a visualization of the finite-momentum dispersion. The quantitative characterization is based on the validated ray-resolved envelope in Fig.~\ref{main:fig:3}a.

This finite-momentum band compression has a spectral consequence. Figure~\ref{main:fig:3}d compares the total density of states (DOS) and the DOS projected onto the top three layers for pristine and magic configurations, obtained by summing all 34 eigenvalue branches over a common momentum domain with identical broadening and normalization (see Note~3 of the Supplemental Material~\footnote{See Supplemental Material for supplementary notes and figures.}). The magic spectrum exhibits a pronounced peak a few meV below its band-centered reference, whereas the pristine spectrum has a much weaker spectral concentration in the same narrow energy interval. The enhancement is also evident in the top-three-layer projected DOS, consistent with the contribution of near-surface orbitals. The energy origin here is the band-centered reference, not the chemical potential.

\subsection*{Thickness dependence and the role of finite-depth kinetics}

\begin{figure}[tbp]\centering

\includegraphics[width=\linewidth,height=.78\textheight,keepaspectratio]{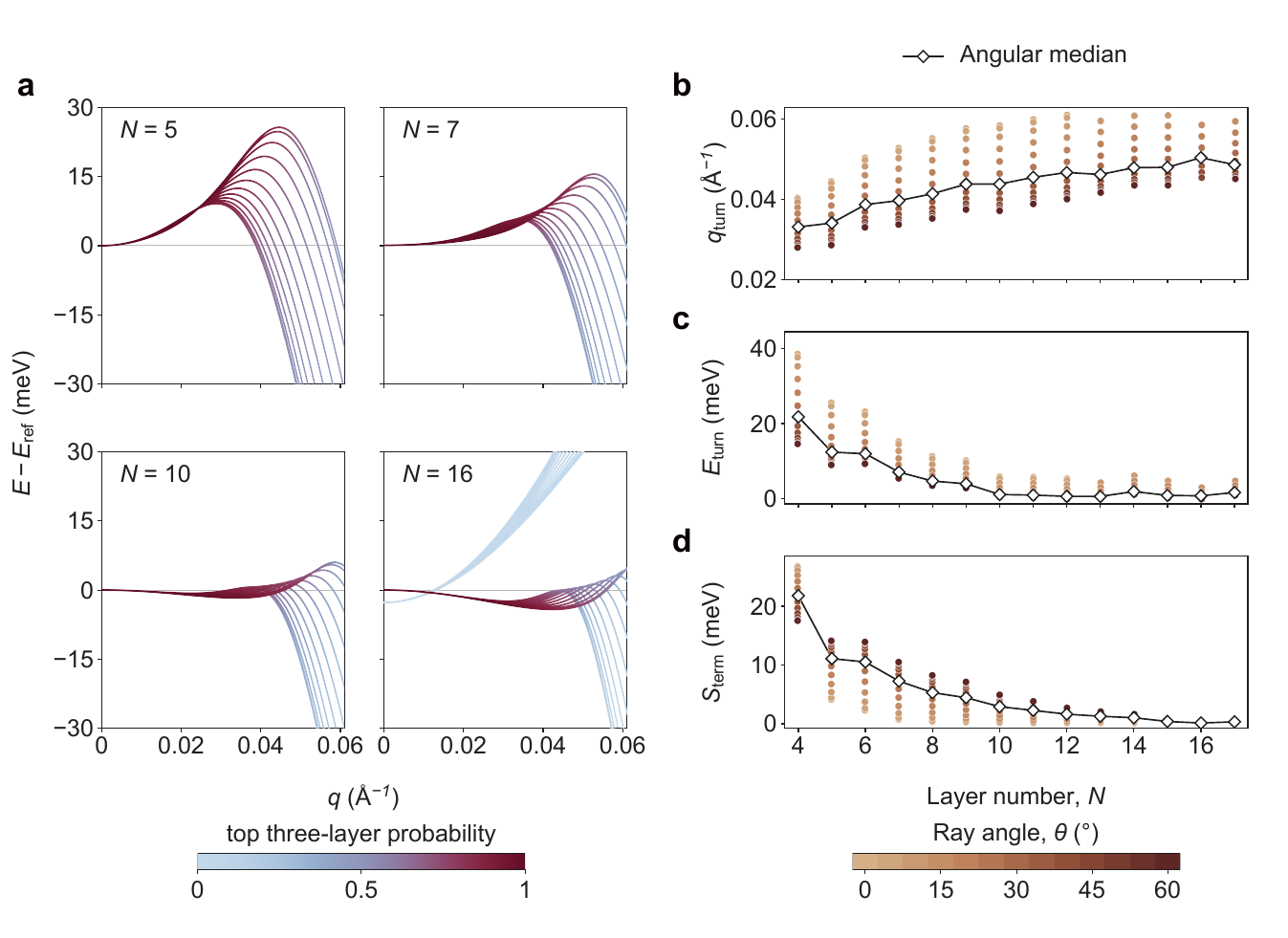}

\caption{Thickness dependence of electrostatic magic bands. a, Full-band near-reference spectra for N = 5, 7, 10 and 16 along 13 momentum directions, colored by the top-three-layer probability. b, Thickness dependence of the Gen1 turnover position q\ensuremath{_{\mathrm{turn}}}. c, Corresponding signed turnover energy E\ensuremath{_{\mathrm{turn}}}. d, Absolute local kinetic sensitivity S\ensuremath{_{\mathrm{term}}} to the remote terminal coupling, evaluated at each thickness's q\ensuremath{_{c}} and \ensuremath{\lambda} = 1 with the self-consistent potential held fixed. In b--d, colored circles denote individual valid momentum directions and open diamonds their angular medians; colors encode the ray angle. The turnover analysis excludes rays without a valid turning point.}\label{main:fig:4}

\end{figure}

To reveal how the extended rhombohedral network contributes to flatness, we examine the thickness dependence of the reconstructed band. Figure~\ref{main:fig:4}a compares all eigenvalues in the near-reference energy window for N = 5, 7, 10 and 16, each at its own selected self-consistent electrostatic condition. The complete displayed thickness series is given in Supplementary Fig.~S1. Thin stacks exhibit a pronounced finite-momentum energy excursion, with a rapid downturn along many sampled directions. With increasing thickness, the weakly dispersive portion generally extends over a larger momentum interval and the characteristic energy excursion decreases. The different layer numbers thus sample a family of electrostatically optimized states, rather than stacks with an identical surface potential or carrier density.

We quantify this evolution using the finite-momentum turning point q\ensuremath{_{\mathrm{turn}}}, defined as a sampled interior maximum of the signed Gen1 energy followed by a decrease, and its energy E\ensuremath{_{\mathrm{turn}}} relative to the Gen1 valley-center reference. These quantities are obtained separately along each valid momentum direction. Figures~\ref{main:fig:4}b and \ref{main:fig:4}c summarize the ray-resolved results and angular medians for N = 4--17. The characteristic turnover generally moves outward, from about 0.03 to 0.05 \ensuremath{\text{\AA}}\ensuremath{^{-1}}, while the associated energy decreases from tens of meV to the few-meV scale. These are overall trends with angular variation and local nonmonotonicity, rather than a strict scaling law. The ray-resolved turnover q\ensuremath{_{\mathrm{turn}}} and the all-ray bandwidth crossover q\ensuremath{_{c}} in Fig.~\ref{main:fig:3}a characterize distinct features of the dispersion.

The thickness evolution suggests that the kinetic influence of the remote termination becomes weaker in thicker stacks. To examine this contribution directly, we scale only the original kinetic couplings between the last graphene layer and the remainder of the stack by \ensuremath{\lambda}, holding the self-consistent potential profile fixed. At \ensuremath{\lambda} = 1 and each thickness's own q\ensuremath{_{c}}, we quantify the local kinetic sensitivity using the absolute Hellmann--Feynman response S\ensuremath{_{\mathrm{term}}}~=~|\ensuremath{\langle}\ensuremath{\psi}|\ensuremath{\partial}H/\ensuremath{\partial}\ensuremath{\lambda}|\ensuremath{\psi}\ensuremath{\rangle}|. The angular medians in Fig.~\ref{main:fig:4}d decrease from the tens-of-meV scale for the thinnest plotted stack to below 1 meV for the thickest stacks. This response measures kinetic sensitivity rather than the probability on the last layer. The controlled intervention supports the picture that the remote boundary constrains the reconstructed dispersion in thin stacks, whereas its influence diminishes with thickness. Because the electrostatic profile and layer number are held fixed during the intervention, it identifies a contributor to the physical thickness evolution rather than its unique cause.

\section*{Summary and Discussion}

Electrostatic flat-band regeneration differs from simply shifting or filling the native surface band. The same electrostatic potential increases the dispersion of that band while suppressing the kinetic-energy scale in a distinct interlayer-hybridized sector. The ARPES evolution, self-consistent full-band calculations and branch-selective kinetic analysis support this interpretation. Regeneration refers to the reappearance of weak dispersion, not the restoration of the original electronic state.

The microscopic origin of the reconstructed flat band differs from that of the native flat band of RG. In the ideal chiral nearest-neighbor model, the low-energy coupling between the two outer non-dimer orbitals requires high-order propagation through the stack, suppressing the surface dispersion as q\ensuremath{^{N}} near the valley \cite{ref21}. Gen1 instead arises from opposing virtual kinetic corrections in an interlayer-hybridized sector. Electrostatic detuning controls their relative contributions through the orbital composition and propagation energy denominators. The analogy with a moiré magic angle is the tunable suppression of kinetic energy, rather than a common microscopic mechanism. The physically relevant magic condition is the reduction of bandwidth over a finite momentum interval, not merely the vanishing of one local curvature coefficient.

The reconstructed band's momentum-dependent wave function, together with its thickness evolution, shows why the flatness cannot be understood from a local dimer alone. The widening characteristic momentum range and decreasing energy excursion are accompanied by a markedly reduced sensitivity to the remote termination. These findings identify finite-depth kinetic embedding as a contributor to flat-band formation, while leaving room for the concurrent evolution of screening and orbital composition.

The repeated layer--orbital connectivity of RG suggests that electrostatic magic is not restricted to the surface-adjacent dimer. The extended self-consistent doping sequence in Supplementary Fig.~S2 illustrates a second-generation low-dispersion state (Gen2) associated with a deeper dimer sector, at a transferred density of approximately 1.40~\ensuremath{\times}~10\ensuremath{^{14}}~cm\ensuremath{^{-2}}. Within the ideal exponential-potential model, the same kinetic-cancellation mechanism extends to Gen3 and higher interior generations, which require progressively stronger surface detuning (Supplementary Note~5). The ideal hierarchy characterizes local curvature cancellation; the finite-momentum bandwidth and experimental accessibility of these states depend on screening, accessible potentials and higher-order propagation. Electrostatic control thus offers a possible means of engineering both the bandwidth and the layer--orbital character of reconstructed narrow bands.

The narrow reconstructed band and enhanced band-centered DOS provide a starting point for exploring correlated electronic states. In RG, native narrow bands already support a variety of interaction-driven phases under electrical control \cite{ref08,ref09,ref10,ref11,ref12,ref13}. The distinct layer and orbital composition of the reconstructed band changes the momentum-dependent interaction form factors relative to the native surface sector. Although the present experiments use potassium adsorption, suitably designed gates could in principle generate a similar electrostatic detuning. Dual-gate control may offer independent tuning of carrier density and displacement field, providing a route to place the reconstructed band near the Fermi level while tuning its dispersion. The required potential profile and accessible density range are device dependent. The present DOS enhancement does not by itself establish an enhanced Fermi-level DOS, an isolated partially filled band or a particular ordered state; these possibilities require further studies of filling, screening and residual interactions. More broadly, balancing competing virtual kinetic contributions by electrostatic detuning offers an alternative route to designing narrow bands without changing lattice periodicity.

\section*{Methods}

\subsection*{Sample preparation and ARPES}

The rhombohedral graphene sample was epitaxially grown on a 4\ensuremath{^\circ} off-axis 4H-SiC substrate using our previously reported single-step growth method \cite{ref22}. ARPES measurements were performed using a helium discharge lamp, with an energy resolution of 20 meV and an angular resolution of approximately 0.2\ensuremath{^\circ}. Electron doping was introduced by successive in situ potassium depositions, with the deposition duration controlling the doping level.

The experimental equivalent carrier density n\ensuremath{_{\mathrm{eq}}} was estimated by matching the measured Fermi wavevector of the dominant surface-derived band to the self-consistent calculations and assigning the total transferred density n\ensuremath{_{\mathrm{ext}}} of the corresponding solution. This spectroscopically calibrated estimate exploits the largest and most clearly resolved Fermi-surface feature without requiring identification of all weaker or overlapping pockets.

\subsection*{Electronic structure and self-consistent electrostatics}

We describe ABC-stacked \(N\)-layer graphene using the valley-centered Slonczewski--Weiss--McClure (SWMcC) Hamiltonian \cite{ref15,ref16} in the basis \(\left( {A}_{1},{B}_{1},\ldots ,{A}_{N},{B}_{N} \right)\), with layer 1 at the exposed surface. The hopping parameters are \({\gamma }_{0}=3.000\), \({\gamma }_{1}=0.390\), \({\gamma }_{2}=-0.020\), \({\gamma }_{3}=0.315\) and \({\gamma }_{4}=0.044\) eV, with a dimer-site energy offset \(\Delta '=0.050\) eV. The lattice constant is \(a=2.46\) \ensuremath{\text{\AA}}. 

One-sided electrostatic doping is treated self-consistently within the Hartree approximation \cite{ref17,ref18,ref19,ref20}. A common potential \({U}_{l}\) is applied to both orbitals of layer \(l\). For a prescribed transferred electron density \({n}_{\mathrm{ext}}\), the layer occupations and chemical potential are determined subject to the total charge constraint. The potential is updated using Gauss's law for charged planes,

\begin{equation}\label{main:eq:hartree}
{U}_{l+1}-{U}_{l}=\frac{{e}^{2}d}{{\epsilon }_{0}{\epsilon }_{\perp }}\left( {n}_{\mathrm{ext}}-\sum_{j=1}^{l}{\Delta }{n}_{j} \right),
\end{equation}

where \(\Delta {n}_{j}\) is the induced electron density relative to neutrality, \(d=3.35\) \ensuremath{\text{\AA}} and \({\epsilon }_{\perp }=2\) is the effective perpendicular relative permittivity. The numerical implementation and complete selected potential profile are given in Supplementary Note~1.

\subsection*{Minimal model}

To isolate the kinetic mechanism, we retain only \({\gamma }_{0}\) and \({\gamma }_{1}\) and impose \({U}_{l}=-V{\alpha }^{l-1}\). The representative calculation uses \(N=17\), \(V=0.605\) eV and \(\alpha =0.5\). The surface- and bulk-directed kinetic corrections are obtained by Schur downfolding onto each local upper or lower dimer eigenstate (Supplementary Note~2). The finite-momentum and thickness analyses are described in Supplementary Notes~3 and 4.

\section*{Data Availability}

The data supporting the findings of this study are available within the article and its Supplementary Information. All raw data generated during this study are available from the corresponding author upon reasonable request. The code used in this study is available from the corresponding author upon request.

\begin{acknowledgments}

This work was primarily supported by the National Natural Science Foundation of China (NSFC) (Grants No. 12404083 and No. 12274329).

\end{acknowledgments}
\section*{Author Contributions}

N.X. conceived the project and supervised the research. H.Z., S.L. and A.H. performed the ARPES measurements, with assistance from P.L., X.W., S.Y. and D.Q. H.Z. and N.X. analysed the experimental data. N.X. developed the theoretical model and performed the numerical calculations. N.X. and H.Z. wrote the manuscript with input from all authors. All authors discussed the results and commented on the manuscript.

\bibliographystyle{apsrev4-2}

\bibliography{references}

\begin{thebibliography}{23}%
\makeatletter
\providecommand \@ifxundefined [1]{%
 \@ifx{#1\undefined}
}%
\providecommand \@ifnum [1]{%
 \ifnum #1\expandafter \@firstoftwo
 \else \expandafter \@secondoftwo
 \fi
}%
\providecommand \@ifx [1]{%
 \ifx #1\expandafter \@firstoftwo
 \else \expandafter \@secondoftwo
 \fi
}%
\providecommand \natexlab [1]{#1}%
\providecommand \enquote  [1]{``#1''}%
\providecommand \bibnamefont  [1]{#1}%
\providecommand \bibfnamefont [1]{#1}%
\providecommand \citenamefont [1]{#1}%
\providecommand \href@noop [0]{\@secondoftwo}%
\providecommand \href [0]{\begingroup \@sanitize@url \@href}%
\providecommand \@href[1]{\@@startlink{#1}\@@href}%
\providecommand \@@href[1]{\endgroup#1\@@endlink}%
\providecommand \@sanitize@url [0]{\catcode `\\12\catcode `\$12\catcode
  `\&12\catcode `\#12\catcode `\^12\catcode `\_12\catcode `\%12\relax}%
\providecommand \@@startlink[1]{}%
\providecommand \@@endlink[0]{}%
\providecommand \url  [0]{\begingroup\@sanitize@url \@url }%
\providecommand \@url [1]{\endgroup\@href {#1}{\urlprefix }}%
\providecommand \urlprefix  [0]{URL }%
\providecommand \Eprint [0]{\href }%
\providecommand \doibase [0]{https://doi.org/}%
\providecommand \selectlanguage [0]{\@gobble}%
\providecommand \bibinfo  [0]{\@secondoftwo}%
\providecommand \bibfield  [0]{\@secondoftwo}%
\providecommand \translation [1]{[#1]}%
\providecommand \BibitemOpen [0]{}%
\providecommand \bibitemStop [0]{}%
\providecommand \bibitemNoStop [0]{.\EOS\space}%
\providecommand \EOS [0]{\spacefactor3000\relax}%
\providecommand \BibitemShut  [1]{\csname bibitem#1\endcsname}%
\let\auto@bib@innerbib\@empty
\bibitem [{\citenamefont {Sutherland}(1986)}]{ref01}%
  \BibitemOpen
  \bibfield  {author} {\bibinfo {author} {\bibfnamefont {B.}~\bibnamefont
  {Sutherland}},\ }\href {https://doi.org/10.1103/PhysRevB.34.5208} {\bibfield
  {journal} {\bibinfo  {journal} {Phys. Rev. B}\ }\textbf {\bibinfo {volume}
  {34}},\ \bibinfo {pages} {5208} (\bibinfo {year} {1986})}\BibitemShut
  {NoStop}%
\bibitem [{\citenamefont {Leykam}\ \emph {et~al.}(2018)\citenamefont {Leykam},
  \citenamefont {Andreanov},\ and\ \citenamefont {Flach}}]{ref02}%
  \BibitemOpen
  \bibfield  {author} {\bibinfo {author} {\bibfnamefont {D.}~\bibnamefont
  {Leykam}}, \bibinfo {author} {\bibfnamefont {A.}~\bibnamefont {Andreanov}},\
  and\ \bibinfo {author} {\bibfnamefont {S.}~\bibnamefont {Flach}},\ }\href
  {https://doi.org/10.1080/23746149.2018.1473052} {\bibfield  {journal}
  {\bibinfo  {journal} {Adv. Phys. X}\ }\textbf {\bibinfo {volume} {3}},\
  \bibinfo {pages} {1473052} (\bibinfo {year} {2018})}\BibitemShut {NoStop}%
\bibitem [{\citenamefont {Bistritzer}\ and\ \citenamefont
  {MacDonald}(2011)}]{ref03}%
  \BibitemOpen
  \bibfield  {author} {\bibinfo {author} {\bibfnamefont {R.}~\bibnamefont
  {Bistritzer}}\ and\ \bibinfo {author} {\bibfnamefont {A.~H.}\ \bibnamefont
  {MacDonald}},\ }\href {https://doi.org/10.1073/pnas.1108174108} {\bibfield
  {journal} {\bibinfo  {journal} {Proc. Natl. Acad. Sci. USA}\ }\textbf
  {\bibinfo {volume} {108}},\ \bibinfo {pages} {12233} (\bibinfo {year}
  {2011})}\BibitemShut {NoStop}%
\bibitem [{\citenamefont {Andrei}\ and\ \citenamefont
  {MacDonald}(2020)}]{ref04}%
  \BibitemOpen
  \bibfield  {author} {\bibinfo {author} {\bibfnamefont {E.~Y.}\ \bibnamefont
  {Andrei}}\ and\ \bibinfo {author} {\bibfnamefont {A.~H.}\ \bibnamefont
  {MacDonald}},\ }\href {https://doi.org/10.1038/s41563-020-00840-0} {\bibfield
   {journal} {\bibinfo  {journal} {Nat. Mater.}\ }\textbf {\bibinfo {volume}
  {19}},\ \bibinfo {pages} {1265} (\bibinfo {year} {2020})}\BibitemShut
  {NoStop}%
\bibitem [{\citenamefont {Cao}\ \emph {et~al.}(2018{\natexlab{a}})\citenamefont
  {Cao} \emph {et~al.}}]{ref05}%
  \BibitemOpen
  \bibfield  {author} {\bibinfo {author} {\bibfnamefont {Y.}~\bibnamefont
  {Cao}} \emph {et~al.},\ }\href {https://doi.org/10.1038/nature26154}
  {\bibfield  {journal} {\bibinfo  {journal} {Nature}\ }\textbf {\bibinfo
  {volume} {556}},\ \bibinfo {pages} {80} (\bibinfo {year}
  {2018}{\natexlab{a}})}\BibitemShut {NoStop}%
\bibitem [{\citenamefont {Cao}\ \emph {et~al.}(2018{\natexlab{b}})\citenamefont
  {Cao}, \citenamefont {Fatemi}, \citenamefont {Fang}, \citenamefont
  {Watanabe}, \citenamefont {Taniguchi}, \citenamefont {Kaxiras},\ and\
  \citenamefont {Jarillo-Herrero}}]{ref06}%
  \BibitemOpen
  \bibfield  {author} {\bibinfo {author} {\bibfnamefont {Y.}~\bibnamefont
  {Cao}}, \bibinfo {author} {\bibfnamefont {V.}~\bibnamefont {Fatemi}},
  \bibinfo {author} {\bibfnamefont {S.}~\bibnamefont {Fang}}, \bibinfo {author}
  {\bibfnamefont {K.}~\bibnamefont {Watanabe}}, \bibinfo {author}
  {\bibfnamefont {T.}~\bibnamefont {Taniguchi}}, \bibinfo {author}
  {\bibfnamefont {E.}~\bibnamefont {Kaxiras}},\ and\ \bibinfo {author}
  {\bibfnamefont {P.}~\bibnamefont {Jarillo-Herrero}},\ }\href
  {https://doi.org/10.1038/nature26160} {\bibfield  {journal} {\bibinfo
  {journal} {Nature}\ }\textbf {\bibinfo {volume} {556}},\ \bibinfo {pages}
  {43} (\bibinfo {year} {2018}{\natexlab{b}})}\BibitemShut {NoStop}%
\bibitem [{\citenamefont {Wu}\ \emph {et~al.}(2023)\citenamefont {Wu},
  \citenamefont {Li}, \citenamefont {Wu}, \citenamefont {Hwang},\ and\
  \citenamefont {Cui}}]{ref07}%
  \BibitemOpen
  \bibfield  {author} {\bibinfo {author} {\bibfnamefont {Y.}~\bibnamefont
  {Wu}}, \bibinfo {author} {\bibfnamefont {D.}~\bibnamefont {Li}}, \bibinfo
  {author} {\bibfnamefont {C.-L.}\ \bibnamefont {Wu}}, \bibinfo {author}
  {\bibfnamefont {H.~Y.}\ \bibnamefont {Hwang}},\ and\ \bibinfo {author}
  {\bibfnamefont {Y.}~\bibnamefont {Cui}},\ }\href
  {https://doi.org/10.1038/s41578-022-00473-6} {\bibfield  {journal} {\bibinfo
  {journal} {Nat. Rev. Mater.}\ }\textbf {\bibinfo {volume} {8}},\ \bibinfo
  {pages} {41} (\bibinfo {year} {2023})}\BibitemShut {NoStop}%
\bibitem [{\citenamefont {Zhou}\ \emph
  {et~al.}(2021{\natexlab{a}})\citenamefont {Zhou} \emph {et~al.}}]{ref08}%
  \BibitemOpen
  \bibfield  {author} {\bibinfo {author} {\bibfnamefont {H.}~\bibnamefont
  {Zhou}} \emph {et~al.},\ }\href {https://doi.org/10.1038/s41586-021-03938-w}
  {\bibfield  {journal} {\bibinfo  {journal} {Nature}\ }\textbf {\bibinfo
  {volume} {598}},\ \bibinfo {pages} {429} (\bibinfo {year}
  {2021}{\natexlab{a}})}\BibitemShut {NoStop}%
\bibitem [{\citenamefont {Zhou}\ \emph
  {et~al.}(2021{\natexlab{b}})\citenamefont {Zhou}, \citenamefont {Xie},
  \citenamefont {Taniguchi}, \citenamefont {Watanabe},\ and\ \citenamefont
  {Young}}]{ref09}%
  \BibitemOpen
  \bibfield  {author} {\bibinfo {author} {\bibfnamefont {H.}~\bibnamefont
  {Zhou}}, \bibinfo {author} {\bibfnamefont {T.}~\bibnamefont {Xie}}, \bibinfo
  {author} {\bibfnamefont {T.}~\bibnamefont {Taniguchi}}, \bibinfo {author}
  {\bibfnamefont {K.}~\bibnamefont {Watanabe}},\ and\ \bibinfo {author}
  {\bibfnamefont {A.~F.}\ \bibnamefont {Young}},\ }\href
  {https://doi.org/10.1038/s41586-021-03926-0} {\bibfield  {journal} {\bibinfo
  {journal} {Nature}\ }\textbf {\bibinfo {volume} {598}},\ \bibinfo {pages}
  {434} (\bibinfo {year} {2021}{\natexlab{b}})}\BibitemShut {NoStop}%
\bibitem [{\citenamefont {Chatterjee}\ \emph {et~al.}(2022)\citenamefont
  {Chatterjee}, \citenamefont {Wang}, \citenamefont {Berg},\ and\ \citenamefont
  {Zaletel}}]{ref10}%
  \BibitemOpen
  \bibfield  {author} {\bibinfo {author} {\bibfnamefont {S.}~\bibnamefont
  {Chatterjee}}, \bibinfo {author} {\bibfnamefont {T.}~\bibnamefont {Wang}},
  \bibinfo {author} {\bibfnamefont {E.}~\bibnamefont {Berg}},\ and\ \bibinfo
  {author} {\bibfnamefont {M.~P.}\ \bibnamefont {Zaletel}},\ }\href
  {https://doi.org/10.1038/s41467-022-33561-w} {\bibfield  {journal} {\bibinfo
  {journal} {Nat. Commun.}\ }\textbf {\bibinfo {volume} {13}},\ \bibinfo
  {pages} {6013} (\bibinfo {year} {2022})}\BibitemShut {NoStop}%
\bibitem [{\citenamefont {Arp}\ \emph {et~al.}(2024)\citenamefont {Arp} \emph
  {et~al.}}]{ref11}%
  \BibitemOpen
  \bibfield  {author} {\bibinfo {author} {\bibfnamefont {T.}~\bibnamefont
  {Arp}} \emph {et~al.},\ }\href {https://doi.org/10.1038/s41567-024-02560-7}
  {\bibfield  {journal} {\bibinfo  {journal} {Nat. Phys.}\ }\textbf {\bibinfo
  {volume} {20}},\ \bibinfo {pages} {1413} (\bibinfo {year}
  {2024})}\BibitemShut {NoStop}%
\bibitem [{\citenamefont {Lu}\ \emph {et~al.}(2024)\citenamefont {Lu},
  \citenamefont {Han}, \citenamefont {Yao}, \citenamefont {Reddy},
  \citenamefont {Yang}, \citenamefont {Seo}, \citenamefont {Watanabe},
  \citenamefont {Taniguchi}, \citenamefont {Fu},\ and\ \citenamefont
  {Ju}}]{ref12}%
  \BibitemOpen
  \bibfield  {author} {\bibinfo {author} {\bibfnamefont {Z.}~\bibnamefont
  {Lu}}, \bibinfo {author} {\bibfnamefont {T.}~\bibnamefont {Han}}, \bibinfo
  {author} {\bibfnamefont {Y.}~\bibnamefont {Yao}}, \bibinfo {author}
  {\bibfnamefont {A.~P.}\ \bibnamefont {Reddy}}, \bibinfo {author}
  {\bibfnamefont {J.}~\bibnamefont {Yang}}, \bibinfo {author} {\bibfnamefont
  {J.}~\bibnamefont {Seo}}, \bibinfo {author} {\bibfnamefont {K.}~\bibnamefont
  {Watanabe}}, \bibinfo {author} {\bibfnamefont {T.}~\bibnamefont {Taniguchi}},
  \bibinfo {author} {\bibfnamefont {L.}~\bibnamefont {Fu}},\ and\ \bibinfo
  {author} {\bibfnamefont {L.}~\bibnamefont {Ju}},\ }\href
  {https://doi.org/10.1038/s41586-023-07010-7} {\bibfield  {journal} {\bibinfo
  {journal} {Nature}\ }\textbf {\bibinfo {volume} {626}},\ \bibinfo {pages}
  {759} (\bibinfo {year} {2024})}\BibitemShut {NoStop}%
\bibitem [{\citenamefont {Dong}\ \emph {et~al.}(2024)\citenamefont {Dong},
  \citenamefont {Patri},\ and\ \citenamefont {Senthil}}]{ref13}%
  \BibitemOpen
  \bibfield  {author} {\bibinfo {author} {\bibfnamefont {Z.}~\bibnamefont
  {Dong}}, \bibinfo {author} {\bibfnamefont {A.~S.}\ \bibnamefont {Patri}},\
  and\ \bibinfo {author} {\bibfnamefont {T.}~\bibnamefont {Senthil}},\ }\href
  {https://doi.org/10.1103/PhysRevLett.133.206502} {\bibfield  {journal}
  {\bibinfo  {journal} {Phys. Rev. Lett.}\ }\textbf {\bibinfo {volume} {133}},\
  \bibinfo {pages} {206502} (\bibinfo {year} {2024})}\BibitemShut {NoStop}%
\bibitem [{\citenamefont {Zhang}\ \emph {et~al.}(2024)\citenamefont {Zhang}
  \emph {et~al.}}]{ref14}%
  \BibitemOpen
  \bibfield  {author} {\bibinfo {author} {\bibfnamefont {H.}~\bibnamefont
  {Zhang}} \emph {et~al.},\ }\href {https://doi.org/10.1073/pnas.2410714121}
  {\bibfield  {journal} {\bibinfo  {journal} {Proc. Natl. Acad. Sci. USA}\
  }\textbf {\bibinfo {volume} {121}},\ \bibinfo {pages} {e2410714121} (\bibinfo
  {year} {2024})}\BibitemShut {NoStop}%
\bibitem [{\citenamefont {Slonczewski}\ and\ \citenamefont
  {Weiss}(1958)}]{ref15}%
  \BibitemOpen
  \bibfield  {author} {\bibinfo {author} {\bibfnamefont {J.~C.}\ \bibnamefont
  {Slonczewski}}\ and\ \bibinfo {author} {\bibfnamefont {P.~R.}\ \bibnamefont
  {Weiss}},\ }\href {https://doi.org/10.1103/PhysRev.109.272} {\bibfield
  {journal} {\bibinfo  {journal} {Phys. Rev.}\ }\textbf {\bibinfo {volume}
  {109}},\ \bibinfo {pages} {272} (\bibinfo {year} {1958})}\BibitemShut
  {NoStop}%
\bibitem [{\citenamefont {McClure}(1957)}]{ref16}%
  \BibitemOpen
  \bibfield  {author} {\bibinfo {author} {\bibfnamefont {J.~W.}\ \bibnamefont
  {McClure}},\ }\href {https://doi.org/10.1103/PhysRev.108.612} {\bibfield
  {journal} {\bibinfo  {journal} {Phys. Rev.}\ }\textbf {\bibinfo {volume}
  {108}},\ \bibinfo {pages} {612} (\bibinfo {year} {1957})}\BibitemShut
  {NoStop}%
\bibitem [{\citenamefont {McCann}\ and\ \citenamefont {Koshino}(2013)}]{ref17}%
  \BibitemOpen
  \bibfield  {author} {\bibinfo {author} {\bibfnamefont {E.}~\bibnamefont
  {McCann}}\ and\ \bibinfo {author} {\bibfnamefont {M.}~\bibnamefont
  {Koshino}},\ }\href {https://doi.org/10.1088/0034-4885/76/5/056503}
  {\bibfield  {journal} {\bibinfo  {journal} {Rep. Prog. Phys.}\ }\textbf
  {\bibinfo {volume} {76}},\ \bibinfo {pages} {056503} (\bibinfo {year}
  {2013})}\BibitemShut {NoStop}%
\bibitem [{\citenamefont {Koshino}(2010)}]{ref18}%
  \BibitemOpen
  \bibfield  {author} {\bibinfo {author} {\bibfnamefont {M.}~\bibnamefont
  {Koshino}},\ }\href {https://doi.org/10.1103/PhysRevB.81.125304} {\bibfield
  {journal} {\bibinfo  {journal} {Phys. Rev. B}\ }\textbf {\bibinfo {volume}
  {81}},\ \bibinfo {pages} {125304} (\bibinfo {year} {2010})}\BibitemShut
  {NoStop}%
\bibitem [{\citenamefont {Avetisyan}\ \emph {et~al.}(2009)\citenamefont
  {Avetisyan}, \citenamefont {Partoens},\ and\ \citenamefont
  {Peeters}}]{ref19}%
  \BibitemOpen
  \bibfield  {author} {\bibinfo {author} {\bibfnamefont {A.~A.}\ \bibnamefont
  {Avetisyan}}, \bibinfo {author} {\bibfnamefont {B.}~\bibnamefont
  {Partoens}},\ and\ \bibinfo {author} {\bibfnamefont {F.~M.}\ \bibnamefont
  {Peeters}},\ }\href {https://doi.org/10.1103/PhysRevB.79.035421} {\bibfield
  {journal} {\bibinfo  {journal} {Phys. Rev. B}\ }\textbf {\bibinfo {volume}
  {79}},\ \bibinfo {pages} {035421} (\bibinfo {year} {2009})}\BibitemShut
  {NoStop}%
\bibitem [{\citenamefont {Avetisyan}\ \emph {et~al.}(2010)\citenamefont
  {Avetisyan}, \citenamefont {Partoens},\ and\ \citenamefont
  {Peeters}}]{ref20}%
  \BibitemOpen
  \bibfield  {author} {\bibinfo {author} {\bibfnamefont {A.~A.}\ \bibnamefont
  {Avetisyan}}, \bibinfo {author} {\bibfnamefont {B.}~\bibnamefont
  {Partoens}},\ and\ \bibinfo {author} {\bibfnamefont {F.~M.}\ \bibnamefont
  {Peeters}},\ }\href {https://doi.org/10.1103/PhysRevB.81.115432} {\bibfield
  {journal} {\bibinfo  {journal} {Phys. Rev. B}\ }\textbf {\bibinfo {volume}
  {81}},\ \bibinfo {pages} {115432} (\bibinfo {year} {2010})}\BibitemShut
  {NoStop}%
\bibitem [{Note1()}]{Note1}%
  \BibitemOpen
  \bibinfo {note} {See Supplemental Material for supplementary notes and
  figures.}\BibitemShut {Stop}%
\bibitem [{\citenamefont {Min}\ and\ \citenamefont {MacDonald}(2008)}]{ref21}%
  \BibitemOpen
  \bibfield  {author} {\bibinfo {author} {\bibfnamefont {H.}~\bibnamefont
  {Min}}\ and\ \bibinfo {author} {\bibfnamefont {A.~H.}\ \bibnamefont
  {MacDonald}},\ }\href {https://doi.org/10.1103/PhysRevB.77.155416} {\bibfield
   {journal} {\bibinfo  {journal} {Phys. Rev. B}\ }\textbf {\bibinfo {volume}
  {77}},\ \bibinfo {pages} {155416} (\bibinfo {year} {2008})}\BibitemShut
  {NoStop}%
\bibitem [{\citenamefont {Zhong}\ \emph {et~al.}(2026)\citenamefont {Zhong}
  \emph {et~al.}}]{ref22}%
  \BibitemOpen
  \bibfield  {author} {\bibinfo {author} {\bibfnamefont {H.}~\bibnamefont
  {Zhong}} \emph {et~al.},\ }\href@noop {} {\bibinfo {title} {One-step
  epitaxial access to rhombohedral graphene flat-band states on step-bunched
  {SiC}}} (\bibinfo {year} {2026}),\ \Eprint {https://arxiv.org/abs/2607.29022}
  {arXiv:2607.29022} \BibitemShut {NoStop}%
\end{thebibliography}%
\end{document}


\renewcommand{\thepage}{S\arabic{page}}
\maketitle
\providecommand{\SIMainFig}[2]{#2}
\begingroup
\edef\SIRestoreCounters{%
  \noexpand\setcounter{equation}{\number\value{equation}}%
  \noexpand\setcounter{table}{\number\value{table}}%
  \noexpand\setcounter{figure}{\number\value{figure}}%
}
\renewcommand{\theequation}{S\arabic{equation}}
\renewcommand{\thetable}{S\arabic{table}}
\renewcommand{\thefigure}{S\arabic{figure}}
\renewcommand{\theHequation}{si.\arabic{equation}}
\renewcommand{\theHtable}{si.\arabic{table}}
\renewcommand{\theHfigure}{si.\arabic{figure}}
\renewcommand{\figurename}{Supplementary Fig.}
\renewcommand{\tablename}{Supplementary Table}
\setcounter{figure}{0}\setcounter{table}{0}\setcounter{equation}{0}
\section*{Supplementary Information}
\subsection*{Supplementary Note 1. Full Hamiltonian and numerical electrostatics}
\phantomsection\label{si:note:1}
For the positive valley, let \(\kappa ={q}_{x}+i{q}_{y}\) and \(\hbar {v}_{i}=\sqrt{3}a{\gamma }_{i}/2\) (\(i=0,3,4\)). The nonzero blocks for the full Hamiltonian in the basis specified in Methods are
\begin{equation}\label{si:eq:1}
{H}_{ll}=\left( \begin{matrix} {U}_{l}+\Delta '{\eta }_{{A}_{l}} & \hbar {v}_{0}{\kappa }^{*} \\ \hbar {v}_{0}\kappa  & {U}_{l}+\Delta '{\eta }_{{B}_{l}} \end{matrix}\right) ,
\end{equation}
\begin{equation}\label{si:eq:2}
{H}_{l,l+1}=\left( \begin{matrix} -\hbar {v}_{4}{\kappa }^{*} & \hbar {v}_{3}\kappa  \\ {\gamma }_{1} & -\hbar {v}_{4}{\kappa }^{*} \end{matrix}\right) ,\qquad {H}_{l,l+2}=\left( \begin{matrix} 0 & {\gamma }_{2}/2 \\ 0 & 0 \end{matrix}\right) ,
\end{equation}
with their Hermitian conjugates. The indicator \(\eta \) equals one on dimer sites and zero on the two outer non-dimer sites \({A}_{1}\) and \({B}_{N}\).

The change in electron number per unit area in layer \(l\) relative to neutrality is given by
\begin{equation}\label{si:eq:3}
\Delta {n}_{l}=\frac{4}{{\left( 2\pi \right) }^{2}}\sum _{\boldsymbol{q},b}{{w}_{\boldsymbol{q}}}{P}_{l}^{\left( b\right) }\left( \boldsymbol{q}\right) {f}_{T}\left( {E}_{b}\left( \boldsymbol{q}\right) -\mu \right) -{n}_{l}^{\left( 0\right) },
\end{equation}
where \({P}_{l}^{\left( b\right) }={|{\psi }_{{A}_{l}}^{\left( b\right) }|}^{2}+{|{\psi }_{{B}_{l}}^{\left( b\right) }|}^{2}\), \({w}_{\boldsymbol{q}}\) is the momentum-area weight, \({f}_{T}\) is the Fermi function and \({n}_{l}^{\left( 0\right) }\) is the areal electron density in layer \(l\) at neutrality for the same \(N\), evaluated with the same Hamiltonian and quadrature. The factor four accounts for spin and valley degeneracy. We enforce \(\sum _{l}{\Delta }{n}_{l}={n}_{\mathrm{ext}}\), so the electric field below the bottom layer vanishes. The self-consistent integrations use a radial cutoff of 0.18~Å\ensuremath{^{-1}}, 26 radial nodes and nine angular nodes in a threefold sector, with the sector weights extended to the full valley and \({k}_{B}T=2\)~meV. The mean potential of the bottom three layers sets the energy gauge.

The selected 17-layer state has \({n}_{\mathrm{ext}}=4.72912\times {10}^{13}\)~cm\ensuremath{^{-2}} and \(\mu =0.028908\)~eV. Its maximum fixed-point residual is \(3.83\times {10}^{-5}\)~eV. The potential vector in meV, ordered from layer 1 to 17 and rounded for display, is
\[
\begin{aligned}
&-679.123,\ -283.104,\ -142.118,\ -81.899,\ -52.323,\ -36.152,\ -26.514,\ -20.317,\\
&-16.024,\ -12.813,\ -10.213,\ -7.944,\ -5.837,\ -3.789,\ -1.762,\ 0.158,\ 1.604.
\end{aligned}
\]

All frozen-profile diagonalizations use the original full-precision self-consistent vectors. The effective dielectric constant in the uniform-plane electrostatic model does not specify a general finite-momentum screened Coulomb interaction.

\clearpage
\subsection*{Supplementary Note 2. Microscopic origin of kinetic cancellation}
\phantomsection\label{si:note:2}
\begingroup
\setlength{\abovedisplayskip}{4pt plus 2pt minus 2pt}
\setlength{\belowdisplayskip}{4pt plus 2pt minus 2pt}
\textbf{Local dimer reconstruction.} In the minimal model at \(q=0\), the active \({B}_{1}\)--\({A}_{2}\) dimer is described by
\begin{equation}\label{si:eq:4}
{H}_{d}=\left( \begin{matrix} {U}_{1} & {\gamma }_{1} \\ {\gamma }_{1} & {U}_{2} \end{matrix}\right) ,\qquad {E}_{\pm }=\frac{{U}_{1}+{U}_{2}}{2}\pm \Lambda ,
\end{equation}
where \(\delta ={U}_{2}-{U}_{1}=V\left( 1-\alpha \right) >0\) and \(\Lambda =\sqrt{{\gamma }_{1}^{2}+{\delta }^{2}/4}\). The probabilities on the two orbitals of the normalized eigenstates \(|{d}_{\pm }\rangle \) are
\begin{equation}\label{si:eq:5}
{w}_{{B}_{1}}^{\pm }=\frac{1}{2}\left( 1\mp \frac{\delta }{2\Lambda }\right) ,\qquad {w}_{{A}_{2}}^{\pm }=1-{w}_{{B}_{1}}^{\pm }.
\end{equation}

Electrostatic detuning thus increases the \({A}_{2}\) weight of the upper dimer state and the \({B}_{1}\) weight of the lower one.

\textbf{Exact kinetic-channel decomposition.} For either branch, use the rank-one projector \(P=|{d}_{\pm }\rangle \langle {d}_{\pm }|\) and its complement \(R=1-P\), which contains the opposite dimer eigenstate. Define \({G}_{R}\left( E\right) ={\left( E-{H}_{RR}\right) }^{-1}\). The kinetic coupling \(RH|{d}_{\pm }\rangle \) separates into vectors \({t}_{S}\) and \({t}_{B}\) directed initially onto \({A}_{1}\) and \({B}_{2}\), respectively. Eliminating the complementary subspace yields the scalar pole equation
\begin{gather}
E\left( q\right) ={E}_{\pm }+{\Sigma }_{S}\left( E,q\right) +{\Sigma }_{B}\left( E,q\right) +{\Sigma }_{\mathrm{cross}}\left( E,q\right) ,\label{si:eq:6}\\
{\Sigma }_{S}={t}_{S}^{\dagger }{G}_{R}{t}_{S},\qquad {\Sigma }_{B}={t}_{B}^{\dagger }{G}_{R}{t}_{B},\label{si:eq:7}\\
{\Sigma }_{\mathrm{cross}}=2\Re \left( {t}_{S}^{\dagger }{G}_{R}{t}_{B}\right) .\label{si:eq:8}
\end{gather}

For real energies away from poles of the complementary resolvent, these contributions are evaluated at the actual eigenenergy, not at a fixed reference energy. This branch-specific projection is essential: a two-dimensional projector onto the entire active dimer is a different downfolding and does not define the same scalar cross term.

\textbf{Leading curvature.} At small \(q\), the surface channel propagates through \({A}_{1}\), whereas the bulk channel initially propagates through the next \({B}_{2}\)--\({A}_{3}\) dimer. Evaluating their zero-momentum resolvents gives \(E\left( q\right) ={E}_{\pm }+{c}_{2}^{\pm }{q}^{2}+O\left( {q}^{4}\right) \) with
\begin{gather}
{c}_{2,S}^{\pm }={\left( \hbar {v}_{0}\right) }^{2}\frac{{w}_{{B}_{1}}^{\pm }}{{E}_{\pm }-{U}_{1}},\label{si:eq:9}\\
{c}_{2,B}^{\pm }={\left( \hbar {v}_{0}\right) }^{2}\frac{{w}_{{A}_{2}}^{\pm }\left( {E}_{\pm }-{U}_{3}\right) }{\left( {E}_{\pm }-{U}_{2}\right) \left( {E}_{\pm }-{U}_{3}\right) -{\gamma }_{1}^{2}},\label{si:eq:10}
\end{gather}
and \({c}_{2}^{\pm }={c}_{2,S}^{\pm }+{c}_{2,B}^{\pm }\). The cross contribution starts at fourth order for a nondegenerate detuned branch. With the representative parameters in Methods, the upper-branch coefficients are approximately +22.89 and \ensuremath{-}26.58~eV~Å\ensuremath{^{2}}, giving a small residual before rounding the individual contributions (\ensuremath{-}3.68~eV~Å\ensuremath{^{2}}). In contrast, those of the lower branch are \ensuremath{-}104.13 and \ensuremath{-}36.37~eV~Å\ensuremath{^{2}}. The opposite-sign versus same-sign contributions demonstrate the branch-selective kinetic cancellation in \SIMainFig{main:fig:1}{Figs.~1(d) and 1(e)}.

For the native exposed surface orbital, the same dimer resolvent instead gives
\begin{equation}\label{si:eq:11}
E_{A_1}(q)=U_1+(U_2-U_1)(q/q_0)^2+O(q^4),\qquad q_0=\frac{\gamma_1}{\hbar v_0}.
\end{equation}

One-sided detuning therefore generates an ordinary positive quadratic term in the native surface sector while allowing cancellation in the upper-dimer sector.

\textbf{Local cancellation versus finite-momentum flatness.} For the exponential profile, define \(y=\left( {E}_{+}-{U}_{2}\right) /{\gamma }_{1}\) and \(r={y}^{2}\). The local dimer secular equation implies \(\left( {E}_{+}-{U}_{1}\right) /{\gamma }_{1}=1/y\), and \(\left( {E}_{+}-{U}_{3}\right) /{\gamma }_{1}=\left( 1+\alpha \right) y-\alpha /y\). Substitution into the two curvature terms yields the leading-order cancellation condition
\begin{gather}
\left( 1+\alpha \right) {r}^{3}-\left( 1+\alpha \right) {r}^{2}+\left( 1+\alpha \right) r-\alpha =0,\label{si:eq:12}\\
{V}_{{c}_{2}=0}=\frac{{\gamma }_{1}}{1-\alpha }\left( \frac{1}{\sqrt{r}}-\sqrt{r}\right) .\label{si:eq:13}
\end{gather}

For \(\alpha =0.5\), this gives \({V}_{{c}_{2}=0}\simeq 0.654\)~eV, distinct from the representative finite-momentum state at 0.605~eV. At \(q/{q}_{0}=0.8\) in the latter state, the upper-branch surface, bulk and cross corrections are +62.70, \ensuremath{-}71.54 and +10.77~meV, respectively, giving a total, evaluated before rounding, of about +1.92~meV. Higher-order propagation must therefore be retained when assessing finite-momentum flatness. These channel-resolved results apply to the minimal model, whereas the self-consistent SWMcC calculations retain the full kinetic network.

\par\endgroup
\subsection*{Supplementary Note 3. Finite-momentum flatness and spectral concentration}
\phantomsection\label{si:note:3}
\textbf{Band identity and bandwidth.} The reconstructed Gen1 branch is anchored to the detuned upper dimer at the valley center and followed using eigenvector continuity and orbital genealogy. Only uniquely validated actual eigenvalues enter the single-branch analysis; ambiguous points are masked rather than assigned a fixed energy-ordering index or an interpolated energy.

We sample 13 radial directions from 0\ensuremath{^\circ} to 60\ensuremath{^\circ} in steps of 5\ensuremath{^\circ}, using 611 radial nodes up to \({q}_{0}\) for the principal bandwidth analysis. The cumulative bandwidth is
\begin{equation}\label{si:eq:14}
{W}_{\mathrm{global}}\left( Q\right) =\underset{q\leq Q,\theta }{\max }{E}_{\mathrm{Gen1}}\left( q,\theta \right) -\underset{q\leq Q,\theta }{\min }{E}_{\mathrm{Gen1}}\left( q,\theta \right) .
\end{equation}

The extrema include all valid sampled points within the indicated radial interval. The characteristic momentum \({q}_{c}\) is extracted by a constrained continuous two-regime linear fit,
\begin{equation}\label{si:eq:15}
{W}_{\mathrm{fit}}\left( Q\right) ={b}_{1}Q+\left( {b}_{2}-{b}_{1}\right) \max \left( Q-{q}_{c},0\right) ,\qquad {b}_{2}\geq {b}_{1}\geq 0.
\end{equation}

The associated \({W}_{c}={W}_{\mathrm{global}}\left( {q}_{c}\right) \) is evaluated from the sampled envelope rather than the fitted line. The representative states are selected from the validated primary magic region using this finite-bandwidth objective; the crossover fit is a descriptor of the sampled dispersion, not a local effective-mass or turning-point criterion.

For the selected \(N=17\) profile, 7,942 of the 7,943 sampled points are valid. Repeating the dispersion analysis with 1,221 radial nodes changes \({q}_{c}\) and \({W}_{c}\) only modestly (Supplementary Table~\ref{si:table:convergence}). The quoted momenta and bandwidths thus refer to the sampled finite-momentum sector rather than an exact continuum bound.

\begin{table}[!htbp]\centering
\caption{Radial-grid stability of the selected 17-layer dispersion. Both rows use the identical self-consistent potential.}\label{si:table:convergence}
\renewcommand{\arraystretch}{1.15}
\begin{tabular*}{\linewidth}{@{\extracolsep{\fill}}ccc@{}}\toprule
\textbf{Radial nodes per ray} & \textbf{Characteristic momentum (Å\ensuremath{^{-1}})} & \textbf{Bandwidth (meV)}\\\midrule
611 & 0.051317 & 8.220\\
1,221 & 0.051267 & 8.094\\
\bottomrule\end{tabular*}
\end{table}
\textbf{Layer character.} For valid poles we compute \(\langle l\rangle =\sum _{l}{l}{P}_{l}\) and \({P}_{\mathrm{top3}}=\sum _{l=1}^{3}{{P}_{l}}\). For the extended momentum analysis up to approximately 0.10~Å\ensuremath{^{-1}}, means and interquartile intervals are evaluated over the available directions at each momentum. Twelve of the original 13 rays remain after the loss of unique identity along the 55\ensuremath{^\circ} direction. The projected weight identifies participation in the near-surface orbital sector; it is not a photoemission matrix element.

\textbf{Density of states.} The total and top-three-layer projected DOS for pristine and selected 17-layer graphene use identical polar quadratures (108 angular and 274 radial nodes, \(q\lesssim 0.10\)~Å\ensuremath{^{-1}}), all 34 poles and absolute normalization:
\begin{equation}\label{si:eq:16}
{D}_{X}\left( \epsilon \right) =\frac{4}{{\left( 2\pi \right) }^{2}}\sum _{\boldsymbol{q},b}{{w}_{\boldsymbol{q}}}{P}_{X}^{\left( b\right) }\left( \boldsymbol{q}\right) {G}_{\sigma }\left[ \epsilon -\left( {E}_{b}\left( \boldsymbol{q}\right) -{E}_{\mathrm{ref}}\right) \right] ,
\end{equation}
where \({G}_{\sigma }\) is a normalized Gaussian of standard deviation 0.50~meV. The total DOS uses \({P}_{X}=1\); the projected DOS uses the same six-orbital projector \({P}_{X}={P}_{\mathrm{top3}}\) for both states. The DOS has units of eV\ensuremath{^{-1}}~Å\ensuremath{^{-2}}. The pristine and reconstructed spectra are referenced to their respective valley-center energies (0.0000334 and 0.0062697~eV), not to the chemical potentials. This comparison therefore quantifies band-centered spectral concentration rather than the thermodynamic DOS at a common Fermi energy.

\clearpage
\subsection*{Supplementary Note 4. Thickness dependence and terminal kinetic response}
\phantomsection\label{si:note:4}
For \(N=4\)--17, we use independently selected self-consistent potential profiles and the same angular convention as in Supplementary Note~\hyperref[si:note:3]{3}. The all-pole spectra in \SIMainFig{main:fig:4}{Fig. 4a} are colored by \({P}_{\mathrm{top3}}\), not filtered by a Gen1 identity criterion. Supplementary Fig.~\ref{si:fig:S1} extends \SIMainFig{main:fig:4}{Fig. 4a} to the complete displayed thickness series. With increasing thickness, the overall trend is toward weaker dispersion over a broader momentum interval, although the residual dispersion remains direction dependent. Additional poles of small top-three-layer weight enter the same energy window in the thicker stacks; they are retained rather than removed by an orbital-weight threshold.

For each valid ray, \({q}_{\mathrm{turn}}\) is the sampled interior maximum of the signed Gen1 dispersion followed by a decrease within the sampled domain. The associated excursion is
\begin{equation}\label{si:eq:17}
{E}_{\mathrm{turn}}={E}_{\mathrm{Gen1}}\left( {q}_{\mathrm{turn}},\theta \right) -{E}_{\mathrm{Gen1}}\left( 0\right) .
\end{equation}

The turning points are not interpolated or smoothed. Rays without a valid interior turnover are censored rather than assigned a boundary maximum. \SIMainFig{main:fig:4}{Figures~4(b) and 4(c)} summarize the retained ray-resolved results and their medians. The same overall trends are recovered when restricting the comparison to the six common rays between 20\ensuremath{^\circ} and 45\ensuremath{^\circ}, providing a control for the changing angular coverage.

To isolate the remote terminal kinetic response, write
\begin{equation}\label{si:eq:18}
H\left( \lambda \right) =H\left( 1\right) +\left( \lambda -1\right) {H}_{\mathrm{term}},
\end{equation}
where \({H}_{\mathrm{term}}\) contains only the original kinetic blocks connecting the final layer to the rest of the stack and their Hermitian conjugates, including remote-layer hopping where present. The electrostatic profile is fixed. The differential response of an isolated actual pole is
\begin{equation}\label{si:eq:19}
{S}_{\mathrm{HF}}=\frac{\partial {E}_{\mathrm{Gen1}}}{\partial \lambda }=\langle \psi |{H}_{\mathrm{term}}|\psi \rangle ,\qquad \left( \lambda =1\right) .
\end{equation}

For each thickness, \SIMainFig{main:fig:4}{Fig.~4(d)} shows \(S_{\mathrm{term}}(q_c,\theta)=|S_{\mathrm{HF}}(q_c,\theta)|\) for each locally valid ray and the median of these absolute values over the rays. This analysis uses each thickness's own \(q_c\) and is independent of the turnover censoring mask. This differential kinetic response is not the terminal-layer probability: a finite probability on the terminal layer need not imply a large derivative of the eigenenergy. The controlled intervention isolates the sensitivity to remote kinetic coupling at fixed electrostatics; it is not equivalent to physically adding or removing a layer.

\subsection*{Supplementary Note 5. Higher-generation kinetic cancellation}
\phantomsection\label{si:note:5}
The minimal chiral model introduced above extends to deeper interlayer dimers. We define Gen \(j\) as the branch connected to the upper eigenstate of the \(B_j-A_{j+1}\) dimer at the valley center, so Gen1, Gen2 and Gen3 originate from successive dimers. For an interior generation, both surface- and bulk-directed contributions involve virtual propagation through neighboring dimers. The repeated hopping network therefore permits kinetic cancellation in deeper orbital sectors under stronger one-sided detuning.

For the prescribed exponential profile \(U_l=-V\alpha^{l-1}\), evaluating the zero-momentum boundary resolvents of the adjacent dimers gives the analytical quadratic-curvature cancellation amplitude
\begin{equation}\label{si:eq:20}
V_{c_2,j}=\gamma_1\alpha^{-(j-1/2)},\qquad 2\le j\le N-2.
\end{equation}

The interior-generation amplitudes thus scale as \(V_{c_2,j+1}/V_{c_2,j}=\alpha^{-1}\). Gen1 has a distinct surface boundary condition, and the dimer next to the remote termination also requires a boundary correction. For \ensuremath{\alpha} = 0.5 and \(\gamma_1=0.390\)~eV, the ideal curvature-cancellation amplitudes for Gen2 and Gen3 are approximately 1.10 and 2.21~eV, respectively.

These amplitudes characterize cancellation of the local quadratic term rather than the minimum bandwidth over a finite momentum window. In a self-consistent system, the potential profile also evolves with charge redistribution, so the ideal scaling is not a quantitative density law.

Supplementary Fig.~\ref{si:fig:S2} extends the self-consistent 17-layer band evolution in \SIMainFig{main:fig:2}{Fig.~2(c)} to substantially higher carrier densities. While the predominantly second-layer Gen1 band is narrow near 4.73 \ensuremath{\times} 10\ensuremath{^{13}}~cm\ensuremath{^{-2}}, further doping drives this branch to higher binding energy and a distinct, predominantly third-layer low-dispersion branch develops near the chemical potential. The representative Gen2 state occurs at a surface potential of approximately \ensuremath{-}1.88~eV and a transferred density of 1.40 \ensuremath{\times} 10\ensuremath{^{14}}~cm\ensuremath{^{-2}} (bottom-left panel). This sequential reconstruction is consistent with the repeated kinetic-cancellation mechanism, rather than a simple transfer of a single surface state deeper into the stack.

The increasing surface detuning required by the ideal hierarchy and the layer-dependent screening both limit access to higher generations. The computed high-field sequence illustrates Gen2; it does not establish a Gen3 magic state within the sampled density range, nor does its restricted layer projection resolve all deeper orbital contributions. Gen3 and higher generations are predictions of the idealized hierarchy, not experimentally established flat bands. In particular, carrier densities in the high-field calculation are model-dependent estimates within the adopted continuum electrostatics and should not be taken as demonstrated experimental doping levels.

\begin{figure}[!htbp]\centering
\includegraphics[width=\linewidth,height=.70\textheight,keepaspectratio]{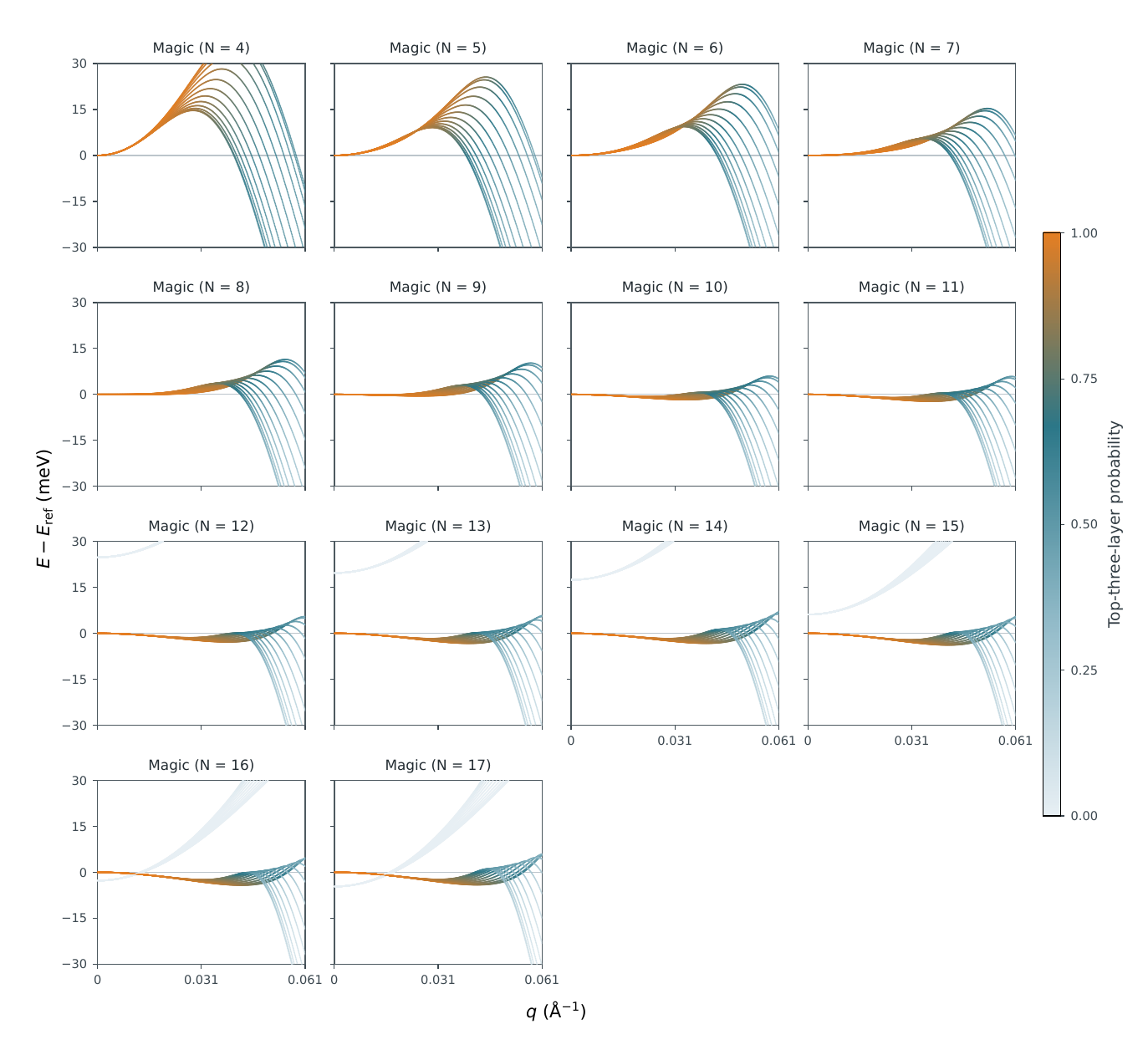}
\caption{Thickness dependence of the reconstructed low-dispersion bands. Full SWMcC spectra for N = 4--17 at their independently selected self-consistent electrostatic profiles. Each panel superposes 13 radial directions from 0\ensuremath{^\circ} to 60\ensuremath{^\circ} in 5\ensuremath{^\circ} steps, with 611 radial nodes up to q\ensuremath{_0} \ensuremath{\approx} 0.061~Å\ensuremath{^{-1}}. Energies are referenced to the Gen1 valley-center energy of each state. Colors indicate the top-three-layer probability on a common 0--1 scale. All actual eigenvalues within the displayed \ensuremath{\pm}30~meV window are included.}\label{si:fig:S1}
\end{figure}

\begin{figure}[!p]\centering
\includegraphics[width=\linewidth,height=.70\textheight,keepaspectratio]{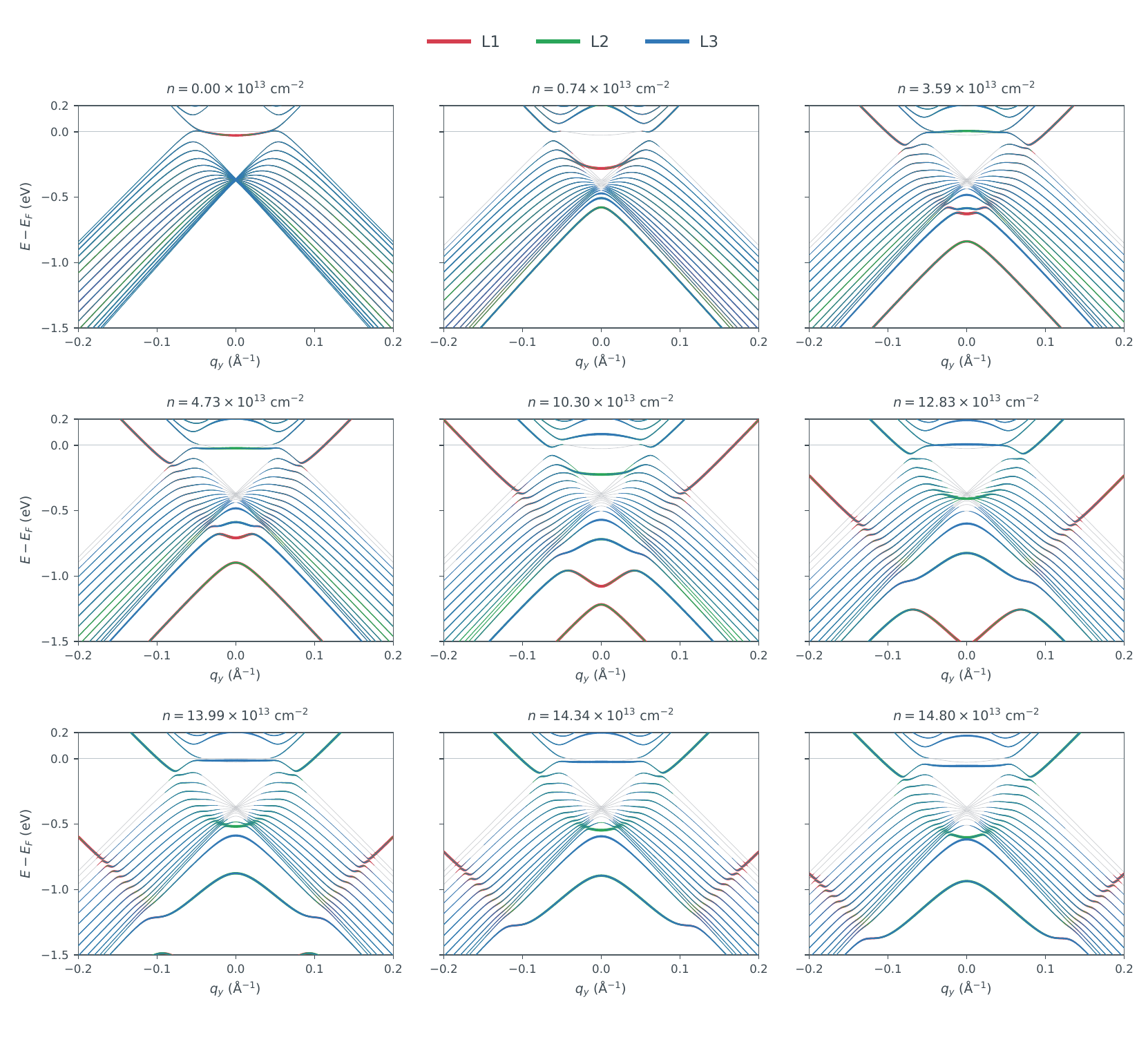}
\caption{Extended electrostatic band evolution in 17-layer rhombohedral graphene. Calculated full SWMcC spectra along q\ensuremath{_y} at nine transferred electron densities, ordered from left to right and top to bottom: 0.00, 0.74, 3.59, 4.73, 10.30, 12.83, 13.99, 14.34 and 14.80 (in units of 10\ensuremath{^{13}}~cm\ensuremath{^{-2}}). Energies are relative to the self-consistent chemical potential. Red, green and blue identify layers 1, 2 and 3, respectively, with line widths representing the corresponding layer probabilities. The gray background shows all 34 eigenvalue branches, clipped to the displayed energy window.}\label{si:fig:S2}
\end{figure}

\clearpage
\SIRestoreCounters
\endgroup